\PassOptionsToPackage{nopatch=eqnum}{microtype}
\PassOptionsToPackage{dvipsnames}{xcolor}
\documentclass[9pt,twocolumn,twoside]{pnas-new}

\usepackage{amsmath,dcolumn,array,graphicx,bm}
\usepackage{jabbrv}
\DefineJournalException{The Annals of Applied Probability}{Ann. Appl. Probab.}
\usepackage{xr-hyper}
\usepackage{hyperref}
\usepackage{microtype}
\usepackage[normalem]{ulem}
\usepackage{soul}
\usepackage[dvipsnames]{xcolor}
\usepackage[bb=pazo]{mathalpha}
\usepackage{xurl}

\usepackage{newpxtext}
\usepackage{mathrsfs}
\usepackage{pnas_submission}

\makeatletter
\patchcmd{\@maketitle}
  {\includegraphics[height=24.5pt,width=66.4pt]{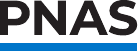}}
  {\phantom{\includegraphics[height=24.5pt,width=66.4pt]{PNAS_Logo.pdf}}}
  {}{\PackageError{sdgame-arxiv}{Could not hide the PNAS logo}{Check the title definition in pnas-new.cls.}}
\makeatother
\fancypagestyle{firststyle}{%
  \fancyhf{}
  \fancyfoot[L]{\footerfont arXiv preprint}
  \fancyfoot[R]{\footerfont\thepage\ of \pageref*{LastPage}}}
\hypersetup{colorlinks=true, allcolors=blue}
\renewcommand{\eqref}[1]{\textup{Eq.~[\ref{#1}]}}
\setboolean{displaywatermark}{false}
\articletype{APPLIED MATHEMATICS}
\leadauthor{Kim and Ghim}
\keywords{Social distancing $|$ Optimal control $|$ Stackelberg game $|$ Crowding-in}

\newcommand{\R}{\mathcal{R}}

\renewcommand{\d}{\mathrm{d}}

\newcommand{\be}{\begin{equation}}
\newcommand{\ee}{\end{equation}}

\begin{document}
\title{Welfare-optimal epidemic control can increase the private burden of distancing}
\author[a]{WooJoong Kim}
\author[a,b,c,1]{Cheol-Min Ghim}
\affil[a]{Department of Physics, Ulsan National Institute of Science and Technology, Ulsan 44919, Korea}
\affil[b]{Department of Biomedical Engineering, Ulsan National Institute of Science and Technology, Ulsan 44919, Korea}
\affil[c]{UNIST-Weizmann Center for Adaptive and Living Matter, Ulsan 44919, Korea}
\authorcontributions{All authors developed the model, performed the research and wrote the paper.}
\authordeclaration{The authors declare no competing interests.}
\correspondingauthor{\textsuperscript{1}To whom correspondence should be addressed. Email: \href{mailto:cmghim@unist.ac.kr}{cmghim@unist.ac.kr}.}

\significancestatement{
When public health authorities provide protection against epidemics, people might be expected to do less to protect themselves. We find that this intuition can fail even when public measures are chosen to minimize society's total costs. In our model, public protection and voluntary distancing work in exactly the same way at any given moment, yet public intervention can increase the total distancing undertaken by individuals. Timing helps make sense of this surprise. Individuals tend to distance earlier in an epidemic, while public protection is concentrated later. By reducing the risk that earlier distancing merely delays infection, anticipated later protection can make private effort more worthwhile. Thus, effective public policy need not lessen individual burdens, and the timing of protection matters.
}

\begin{abstract}
Public mitigation might be expected to relieve the private burden of distancing when it supplies the same protective input. We study welfare-optimal epidemic intervention in a Stackelberg framework, in which an authority commits to a mitigation schedule while anticipating the equilibrium of individual distancing decisions it induces. Despite perfect instantaneous substitutability between public and private effort, welfare-optimal public provision increases cumulative private investment relative to laissez-faire across broad regions of the explored parameter plane. This crowding-in can occur even where laissez-faire investment already exceeds the centralized prescription. The optimal temporal allocation offers a clue: individuals supply most pre-peak investment, while public provision concentrates after private distancing ends. Our interpretation is that individuals value earlier distancing more when they anticipate later public protection against the infection risk their effort defers. Individual-level analysis reveals a related complementarity: individuals can increase their cumulative investment when others invest more in mitigation, despite the contemporaneous incentive to free-ride. The response depends on the timing of infection risk. Lower risk before planned effort allows individuals to carry out more of the same plan before infection interrupts it; lower risk afterward makes earlier effort more worthwhile by reducing the chance that it merely postpones infection. Welfare improvement under optimal intervention therefore need not bring relief from private distancing burdens, and when protection is provided---not only how much---shapes how policy interacts with voluntary effort.
\end{abstract}
\maketitle
\thispagestyle{firststyle}
\abscontent
\Firstpage

Social distancing reduces physical contact and slows epidemic spread, but imposes economic, psychological, and social burdens that accumulate over time~\cite{barrot2021,corrigan2024,li2023}.
For individuals, distancing is an investment in reducing infection risk, requiring decisions about how much effort to expend and for how long.
Its benefits also extend to others, giving mitigation a public-goods character and individuals an incentive to rely on others' efforts~\cite{cato2020,bos2020,barrios2021}.
Public provision might therefore be expected to relieve private burdens, especially when the authority supplies the same mitigation input as individuals and can directly replace their effort.
But does this remain true when a welfare-maximizing authority and individuals each account for the other's choices?

Building on established models of voluntary distancing~\cite{reluga2010} and optimal policy accounting for private equilibrium responses~\cite{schnyder2023,aurell2022}, we examine direct public provision of the same mitigation input that individuals supply voluntarily.
The authority commits to a public investment schedule, and individuals respond by choosing plans that balance infection risk against cumulative distancing costs.
Their population-average investment and public investment enter Susceptible--Infectious--Recovered transmission dynamics only through their sum.
The two inputs are therefore perfect substitutes at each instant: public provision can replace private investment while preserving the same instantaneous mitigation effect.
Individuals, however, choose plans over the whole epidemic, accounting for the public schedule and the resulting infection trajectory, so protection at one time can change the value of private effort at another.
We therefore examine the timing of optimal public provision together with the cumulative private response.

\Endparasplit

Under the computed optimum, individuals supply most pre-peak investment, while public provision is concentrated after private distancing ends; the resulting mitigation period is longer than without public intervention in every case examined where distancing occurs.
Optimal public provision also increases cumulative private investment relative to the laissez-faire equilibrium across broad regions of the explored parameter plane.
This crowding-in can occur even where laissez-faire investment already exceeds the centralized prescription.

To interpret this crowding-in, we ask whether greater mitigation by others can raise an individual's cumulative investment despite the contemporaneous incentive to free-ride.
Individual re-optimization against prescribed population strategies reveals such complementarity and shows how it depends on the temporal redistribution of infection risk.
Only the free-riding contribution links lower infection risk to reduced cumulative investment, and it operates only while the individual is distancing.
Lower risk at earlier times can instead allow planned effort to be carried out before infection interrupts it; lower subsequent risk can make earlier effort more worthwhile by reducing the chance that it merely postpones infection.
This analysis also suggests a reading of the optimal policy: early private distancing leaves an ``infection debt'' for later public provision to address.
Anticipated relief from that debt can make earlier distancing more worthwhile, so public support can reinforce the very private effort it might be expected to replace.

\section*{Results}
\subsection*{Formulation of optimal control problem}
We model distancing as a costly investment $a(t)$ that reduces effective interpersonal contact rates.
Costs represent disutility from distancing and infection, including economic, health, and social burdens.
The population follows modified SIR dynamics~\cite{reluga2010}:
\begin{equation}
\left\{
\begin{aligned}
~\dot{S} &= -\beta(a(t))\,SI \\
~\dot{I} &=  \beta(a(t))\,SI -\gamma I \\
~\dot{R} &= \gamma I
\end{aligned}
\right.
\label{Vanilla-ODE}
\end{equation}
where $S$, $I$, and $R$ are the susceptible, infectious, and recovered fractions, $S+I+R=1$, and $\gamma$ is the recovery rate.
Numerical calculations use
\begin{equation}
\beta(a(t)) := \frac{\beta_0}{1+a(t)/\chi}\,,
\label{hyperbolic_a}
\end{equation}
with characteristic investment scale $\chi$.
Most theoretical analysis requires only a strictly convex, continuously differentiable transmission function, reflecting diminishing returns to distancing.

The authority supplies direct, non-coercive public mitigation $p(t)$, and individuals supply private investment with population average $v(t)$:
\begin{equation}
a(t) = p(t) + v(t).
\label{eq:pv}
\end{equation}
These quantities are per-capita investment rates; we distinguish them from cumulative expenditure where needed.
Given $p(t)\ge0$, each of $N$ individuals chooses an investment plan $v_i(t)\ge0$, followed while susceptible, to minimize
\begin{equation}
J_{i}[v_{i}(t)] = \int_{0}^{\infty}\Big\{v_{i}(t)P_{S}^{(i)}(t) +cP_{I}^{(i)}(t)\Big\}\,\d t\,,
\end{equation}
where $c\ge0$ is the infection cost per unit time and $P_X^{(i)}$ is the probability of occupying compartment $X$.
Individual susceptible--infectious dynamics are specified in Methods.
Because expenditure is weighted by $P_S^{(i)}(t)$, cumulative investment depends on both the investment plan and the probability of remaining susceptible, and can therefore change even when the plan is unchanged.
The authority minimizes total societal cost,
\begin{equation}
\begin{aligned}
J_\mathrm{soc}[p(t)] = \sum_{i=1}^{N}\int_{0}^{\infty}
\Big\{&\big(p(t)+v_{i}(t)\big)P_{S}^{(i)}(t)\\
&+cP_{I}^{(i)}(t)\Big\}\,\d t\,.
\end{aligned}
\label{eq:Jpub}
\end{equation}

The authority commits to $p(t)$ before individuals choose their plans.
In the mean-field limit $N\to\infty$, each individual has negligible influence on the population, and equilibrium requires their common best response to coincide with the population average~\cite{lasry2007,cardaliaguet2015,lacker2018}.
Thus, individuals optimize against the epidemic trajectory generated by aggregate behavior, while the authority anticipates the equilibrium resulting from its announced policy.
The policy problem is nested at three levels: the individual's best response, the population equilibrium, and the authority's welfare optimization.
Three benchmarks organize the analysis.
The \emph{control-only optimum} (CO) minimizes $J_{\mathrm{soc}}$ with $v_i\equiv0$, providing the utilitarian benchmark.
The \emph{laissez-faire} (LF) equilibrium has $p\equiv0$ and individually optimal private investment.
The \emph{adaptive optimum} (AO) chooses $p(t)$ while internalizing the equilibrium private response.
Unlike CO, AO allows individuals to adjust their own investment; unlike LF, it permits public provision chosen with that adjustment in view.
The optimization problems and solution procedures are summarized in Methods, with further formulation details and derivations in Supplementary Notes~\ref{SI-sec:Formulations}, \ref{SI-sec:Follower}, and \ref{SI-sec:AO}.

Measuring time in units of $\gamma^{-1}$, investment rates $(a,p,v)$ and infection cost $c$ in units of $\chi$, and cumulative costs and investments in units of $\chi/\gamma$ leaves two parameters: $\R_0=\beta_0/\gamma$, the basic reproduction number without mitigation, and the normalized infection cost $c$.
We retain the same symbols for the dimensionless quantities throughout.

\begin{figure}[t]
\includegraphics[width=\columnwidth]{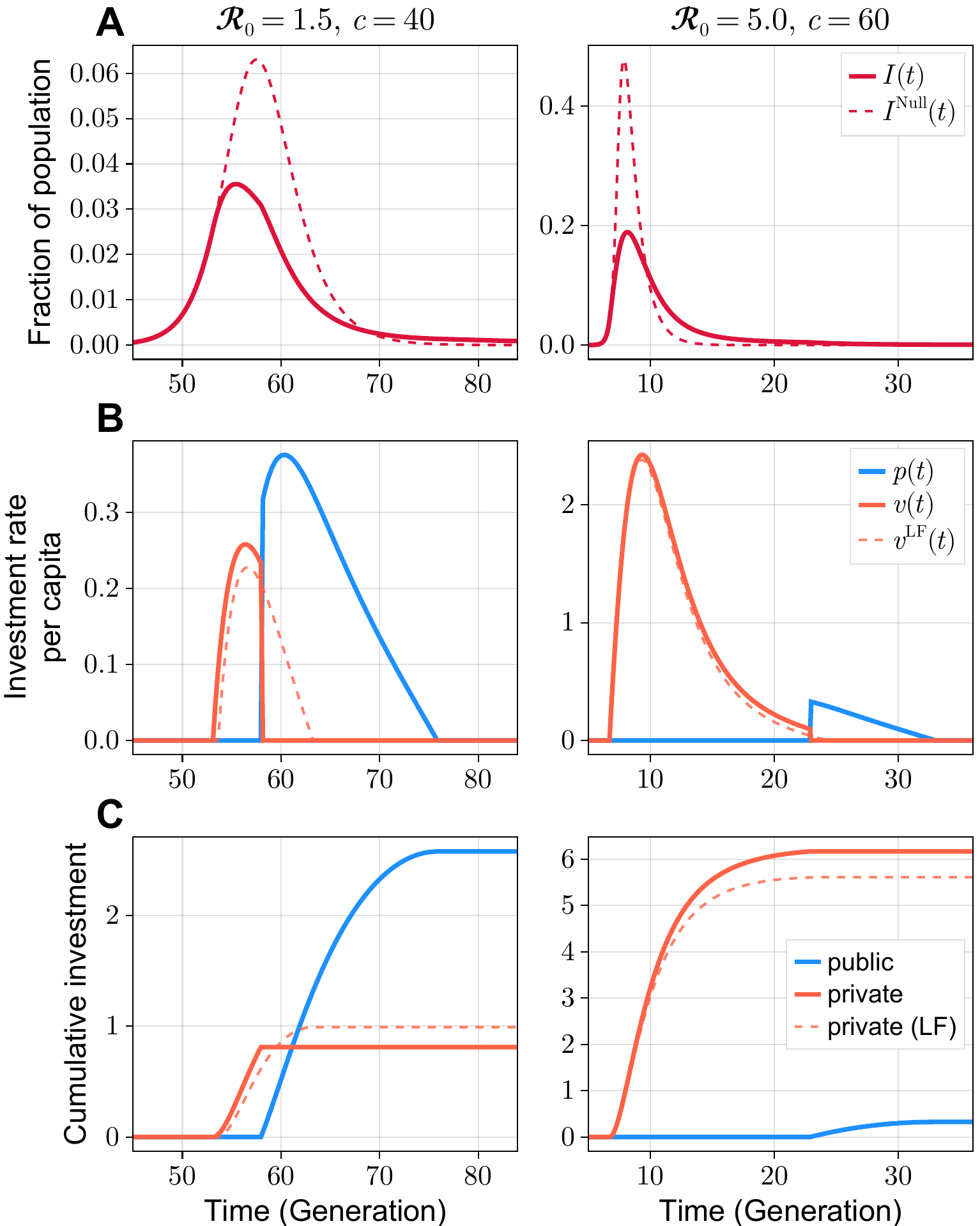}
\caption{\textbf{Temporal allocation of investment in two representative trajectories.} Left column: low-transmission/moderate-cost regime $(\R_0,c)=(1.5,40)$.
Right column: high-transmission/high-cost regime $(\R_0,c)=(5,60)$. (\textbf{A}) Infectious fraction $I(t)$ under the adaptive optimum (solid) and under the no-distancing baseline (dashed). (\textbf{B}) Optimal public investment rate $p(t)$ (solid blue) and the induced private investment rate $v(t)$ (solid orange).
The dashed orange curve is the decentralized laissez-faire benchmark ($p(t)\equiv 0$). (\textbf{C}) Corresponding cumulative investments, $\int_0^t p(t')S(t')\,\d t'$ and $\int_0^t v(t')S(t')\,\d t'$, shown using the same color and line conventions.
Public investment occupies the final mitigation phase in both cases, while cumulative private investment falls below LF in the left column and rises above it in the right.
Time is measured in disease generations, with $t=0$ defined as the introduction of infection.}
\label{fig:time-series}
\end{figure}

\begin{figure}[t]
\includegraphics[width=\columnwidth]{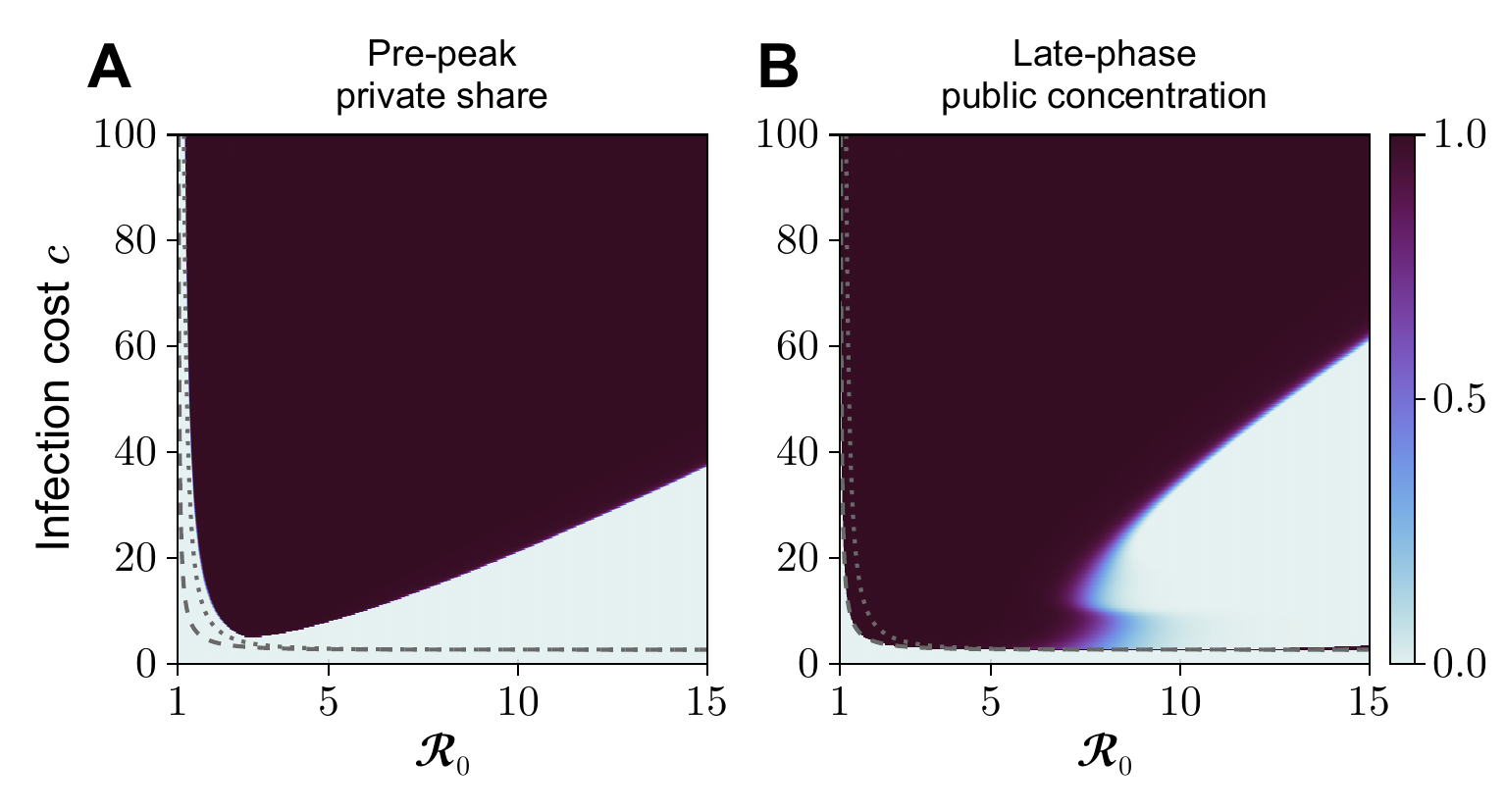}
\caption{\textbf{Temporal specialization of private and public effort across the parameter plane.} (\textbf{A}) Pre-peak private share: the fraction of distancing accumulated before peak prevalence that individuals, rather than the authority, contribute. (\textbf{B}) Late-phase public concentration: the fraction of cumulative public investment deployed after private distancing has ended.
A more conservative measure, using the disappearance of private incentives as the cutoff, also approaches one at high infection cost (fig.~\ref{SI-fig:sfig-late-phase-mm}).
In both panels, ratios with a zero denominator are undefined and displayed as zero.
Dashed and dotted curves mark the public- and LF private-investment activation boundaries, below which the corresponding investment is zero (Supplementary Note~\ref{SI-sec:ActBdry}); later heatmaps show the same curves.
See Methods for the ratio definitions.}
\label{fig:temporal}
\end{figure}

\subsection*{Temporal structure of the adaptive optimum}
The adaptive optimum combines a broadly shared temporal allocation of private and public investment with a regime-dependent change in the private distancing burden.
Figure~\ref{fig:time-series} illustrates these effects in low-transmission/moderate-cost and high-transmission/high-cost settings, relative to the explored ranges $\R_0\in[1,15]$ and $c\in[0,100]$.

Private investment is concentrated earlier in the epidemic, while public investment is concentrated later (Fig.~\ref{fig:time-series}B).
Individuals respond early to rising infection risk, while public provision extends mitigation beyond private distancing.
Across the computed grid, distancing lasts longer under AO than under LF wherever it occurs (Supplementary Fig.~\ref{SI-fig:sfig-prolongation}).
This temporal division also appears across the parameter plane (Fig.~\ref{fig:temporal}).
Where distancing begins before the epidemic peak, individuals supply almost all pre-peak investment (panel A).
The pre-peak private share measures their contribution as a fraction of the total distancing expenditure accumulated before peak prevalence.
Public investment, in turn, falls almost entirely after private distancing ends wherever intervention yields a resolvable welfare improvement (panel B).
These diagnostics, defined in Methods, describe a temporal allocation that emerges from optimization.

The effect on cumulative private investment nevertheless differs between regimes.
At low $\R_0$ and moderate $c$, public provision reduces private investment relative to LF, and joint investment rises mainly through public provision (Fig.~\ref{fig:time-series}C, left).
At high $\R_0$ and high $c$, it instead increases private investment (right).
Thus, even with similar temporal allocation, the adaptive optimum can either relieve or add to the private distancing burden.

\begin{figure}[t!]
\centering
\includegraphics[width=0.9\linewidth]{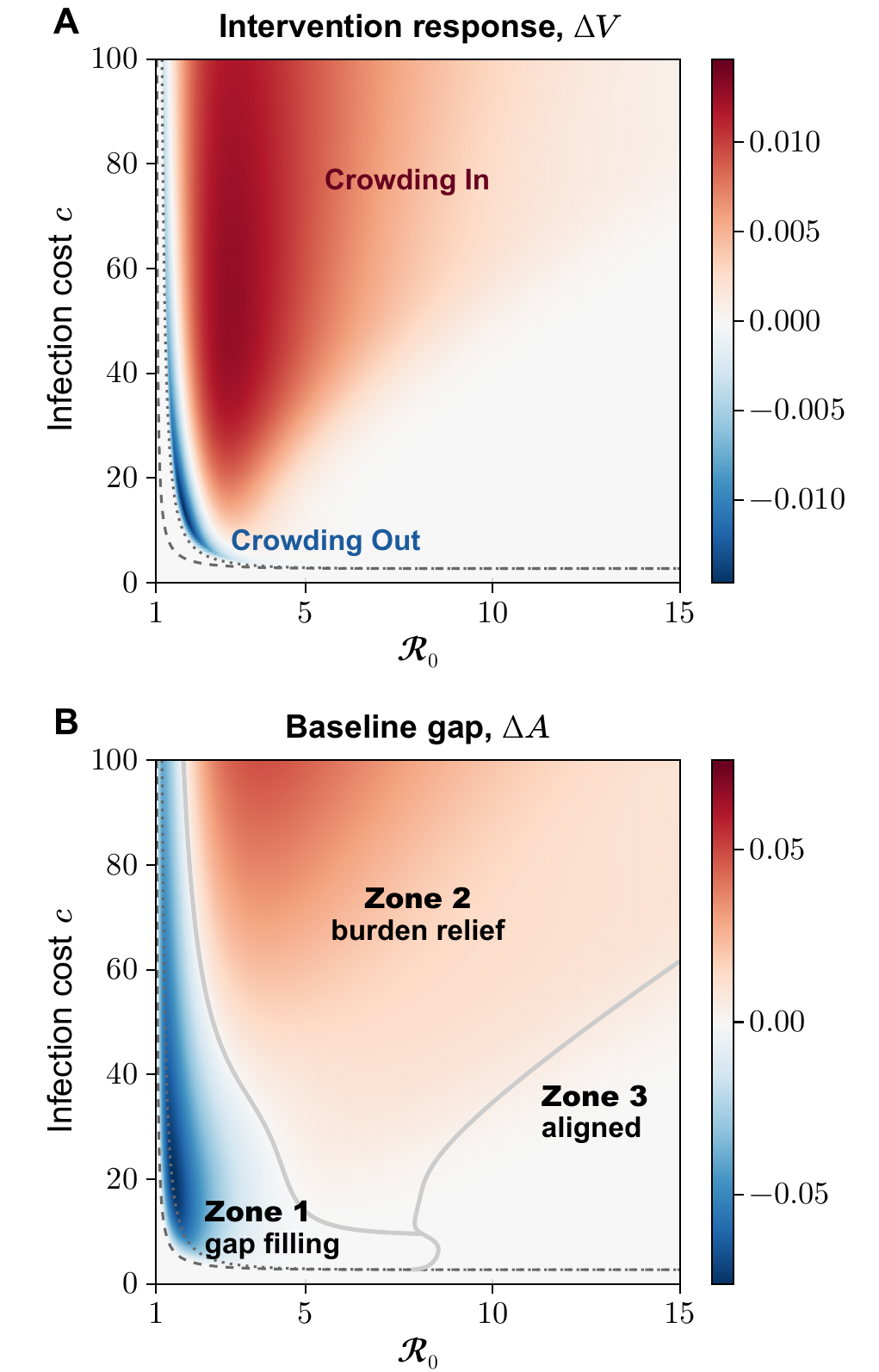}
\caption{\textbf{Crowding-in and decentralized over-investment across the parameter plane.} (\textbf{A}) Change in cumulative private investment from the laissez-faire equilibrium (LF) to the adaptive optimum (AO), $\Delta V=V^\mathrm{AO}-V^\mathrm{LF}$.
Red ($\Delta V>0$) indicates crowding-in, where public provision increases private investment; blue ($\Delta V<0$) indicates crowding-out, where it reduces private investment. (\textbf{B}) Baseline gap in cumulative joint investment between LF and the control-only optimum (CO), $\Delta A=A^\mathrm{LF}-A^\mathrm{CO}$.
Gray curves delimit three regimes for the policy discussion.
Zone~1 ($\Delta A<0$, blue) and Zone~2 ($\Delta A>0$, red) distinguish regions where the baseline comparison suggests gap filling and burden relief, respectively, as preliminary policy aims.
Zone~3 (aligned) comprises cases where active intervention yields no resolvable welfare improvement (Methods).
Color scales show $\Delta V/c$ (A) and $\Delta A/c$ (B); a value of 0.01 corresponds to the infection cost of 1\% of the population.
Dashed and dotted curves mark the public- and LF private-investment activation boundaries, respectively, as in Fig.~\ref{fig:temporal}.}
\label{fig:delV-delA}
\end{figure}

\subsection*{Decentralized over-investment and crowding-in}
The private response to public provision has different implications depending on whether laissez-faire investment falls below or exceeds the centralized prescription.
The public-goods benefit of distancing, together with the instantaneous substitutability of public and private investment, suggests a familiar role for intervention: filling a shortfall in voluntary investment while relieving private burdens.
We assess these expectations through two aggregate comparisons.

The LF--CO gap in cumulative joint investment, $A:=\int_0^\infty[p(t)+v(t)]S(t)\,\mathrm dt$, is
\begin{equation}
\Delta A:=A^{\mathrm{LF}}-A^{\mathrm{CO}}.
\end{equation}
Negative values indicate a shortfall relative to the centralized prescription; positive values indicate an excess.
The AO--LF change in cumulative private investment, $V:=\int_0^\infty v(t)S(t)\,\mathrm dt$, is
\begin{equation}
\Delta V:=V^{\mathrm{AO}}-V^{\mathrm{LF}},
\end{equation}
with $\Delta V>0$ denoting crowding-in and $\Delta V<0$ crowding-out.

The first departure concerns the expected shortfall in voluntary investment.
Across a non-negligible region of the explored parameter plane, LF investment instead exceeds the centralized prescription (Fig.~\ref{fig:delV-delA}B).
Among cases where intervention yields a resolvable welfare improvement, this over-investment defines Zone~2 and suggests burden relief as the preliminary policy aim; under-investment defines Zone~1 and suggests gap filling.
Cases without a resolvable welfare improvement constitute Zone~3 (Methods).

The second departure appears under optimal public provision.
Optimal public provision can increase cumulative private investment relative to LF, even among fully rational and self-interested individuals (Fig.~\ref{fig:delV-delA}A).
This crowding-in is widespread across the explored parameter plane and can occur even where LF investment already exceeds the centralized prescription.
Related departures from public-goods predictions have been reported under structurally different epidemic-distancing formulations as well~\cite{garibaldi2024,rachel2026,li2017,adriani2021}.
Policy design based on presumed crowding-out can therefore misjudge whether public provision relieves or increases the private distancing burden.

To interpret this result, we ask whether greater mitigation by others can raise an individual's cumulative investment.
The equilibrium comparison does not isolate that response.
We therefore let one individual re-optimize against prescribed population trajectories without public provision, then examine how the timing of infection risk shapes the response.

\begin{figure}[t!]
\includegraphics[width=\columnwidth]{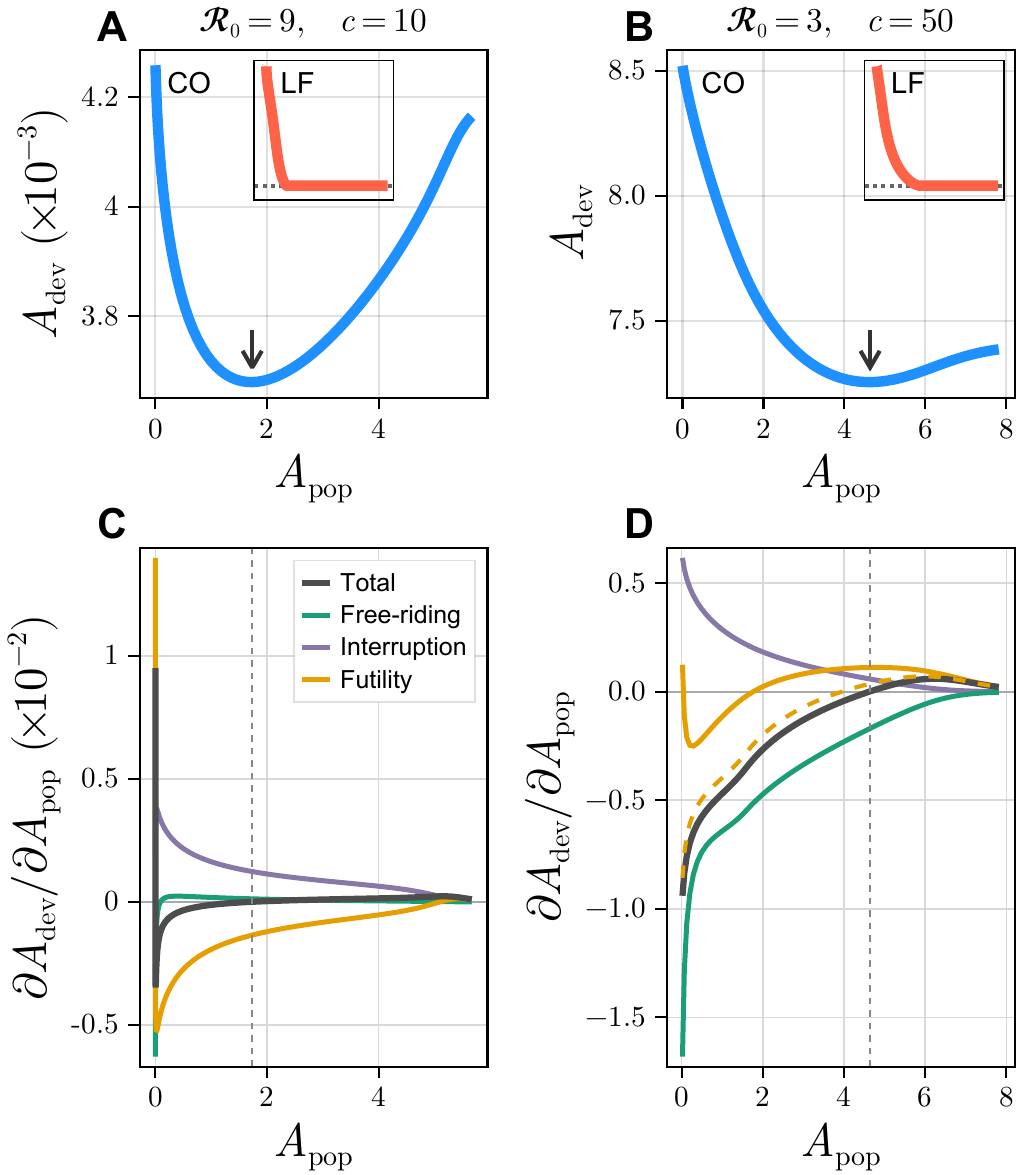}
\caption{\textbf{Unilateral-deviation test: complementarity in cumulative investment and its decomposition.} Left and right columns show $(\R_0,c)=(9,10)$ and $(3,50)$, respectively. (\textbf{A} and \textbf{B}) A single individual re-optimizes without public provision against prescribed CO background trajectories, generated by varying the background infection cost while keeping the individual's cost fixed.
The horizontal axis reports background cumulative investment $A_\mathrm{pop}$.
The deviator's cumulative investment $A_\mathrm{dev}$ initially declines and then turns upward beyond a threshold (arrows), indicating complementarity.
Insets show the corresponding response against an LF background, where $A_\mathrm{dev}$ instead declines overall and eventually falls to zero (horizontal dotted line). (\textbf{C} and \textbf{D}) Decomposition of the response slope $\partial A_\mathrm{dev}/\partial A_\mathrm{pop}$ along the CO background variations in (A) and (B) into free-riding, interruption relief, and futility relief; black gives their total.
Vertical dotted lines mark the minima in (A) and (B), where the deviator begins to complement, rather than substitute for, population investment.
In (C), interruption relief is the only substantial positive contribution at the reversal.
In (D), both interruption and futility relief contribute positively; the dashed orange curve shows the post-distancing component of futility relief, which broadly tracks the total response.
Note the differing vertical scales between columns.
Related results over broader parameter ranges are shown in figs.\,\ref{SI-fig:sfig-dev-lf-sparse}--\ref{SI-fig:sfig-dev-co-dense} and \ref{SI-fig:sfig-sensitivity-co-grid}--\ref{SI-fig:sfig-sensitivity-lf-grid}.}
\label{fig:deviator}
\end{figure}

\subsection*{Two channels of complementarity in cumulative investment}
Consider a single individual, the \textit{deviator}, who may re-optimize while the remainder of the population, the \textit{background}, follows a prescribed strategy $\bar a(t)$ with cumulative investment $A_\mathrm{pop}:=\int_0^\infty \bar a(t)\bar S(t)\,\mathrm{d}t$.
We examine the deviator's response against two background population strategies, LF and CO.
Against an LF-type background (Fig.~\ref{fig:deviator}A and \ref{fig:deviator}B, insets), the cumulative investment resulting from the deviator's optimal response, $A_\mathrm{dev}:=\int_0^\infty v(t)P_S(t)\,\mathrm{d}t$, declines overall as $A_\mathrm{pop}$ increases and eventually falls to zero.
Against a CO-type background (Fig.~\ref{fig:deviator}A and \ref{fig:deviator}B), the response initially moves in the same direction but then turns upward.
This positive response, which we call \textit{complementarity in cumulative investment}, provides an individual-level counterpart to the crowding-in.
The reversal raises a more basic question: why can greater mitigation by others ever lead an individual to take on more distancing?

To understand this reversal, we ask how a small change in background prevalence at each time affects the deviator's optimal cumulative investment.
The resulting functional derivative separates the response into three contributions (Methods, \eqref{isensitivity}).
The familiar \textit{free-riding} contribution captures the reduction in planned investment when contemporaneous infection risk falls and is the only contribution through which lower prevalence can reduce cumulative investment.
Distancing, however, links effort at one time to infection risk at others.
If infection arrives before a later part of the distancing plan is reached, that future effort is lost; lower earlier risk allows the individual to remain susceptible and carry out more of the same plan (\textit{interruption relief}).
Conversely, lower subsequent risk reduces the chance that earlier effort merely delays rather than averts infection, making that effort more worthwhile and strengthening earlier planned investment (\textit{futility relief}).
These contributions differ in their temporal reach: free-riding operates only while the deviator is distancing.
Outside this period, a reduction in infection risk acts through interruption relief alone before distancing begins, and through futility relief alone after it ends.

Integrating these time-resolved contributions over the prevalence changes generated along each background variation gives the response-slope decomposition in Fig.~\ref{fig:deviator}C and \ref{fig:deviator}D.
At $(\R_0,c)=(9,10)$, interruption relief is the only substantial positive contribution at the reversal.
In this high-$\R_0$ example, infection spreads rapidly and can foreclose planned effort; background mitigation reduces this interruption and allows more of the plan to be realized.
At $(\R_0,c)=(3,50)$, both interruption and futility relief contribute positively at the reversal.
The total response broadly tracks the post-distancing component of futility relief, suggesting that the other contributions largely cancel one another.
This component reflects how lower infection risk after distancing ends makes earlier effort less likely to result merely in delayed infection.

Whether mitigation reinforces private effort therefore depends on how it reshapes infection risk over time.
We next examine these changes under LF and CO, both to interpret the contrasting individual responses and to inform our reading of the optimal policy.

\begin{figure}[t!]
\includegraphics[width=\columnwidth]{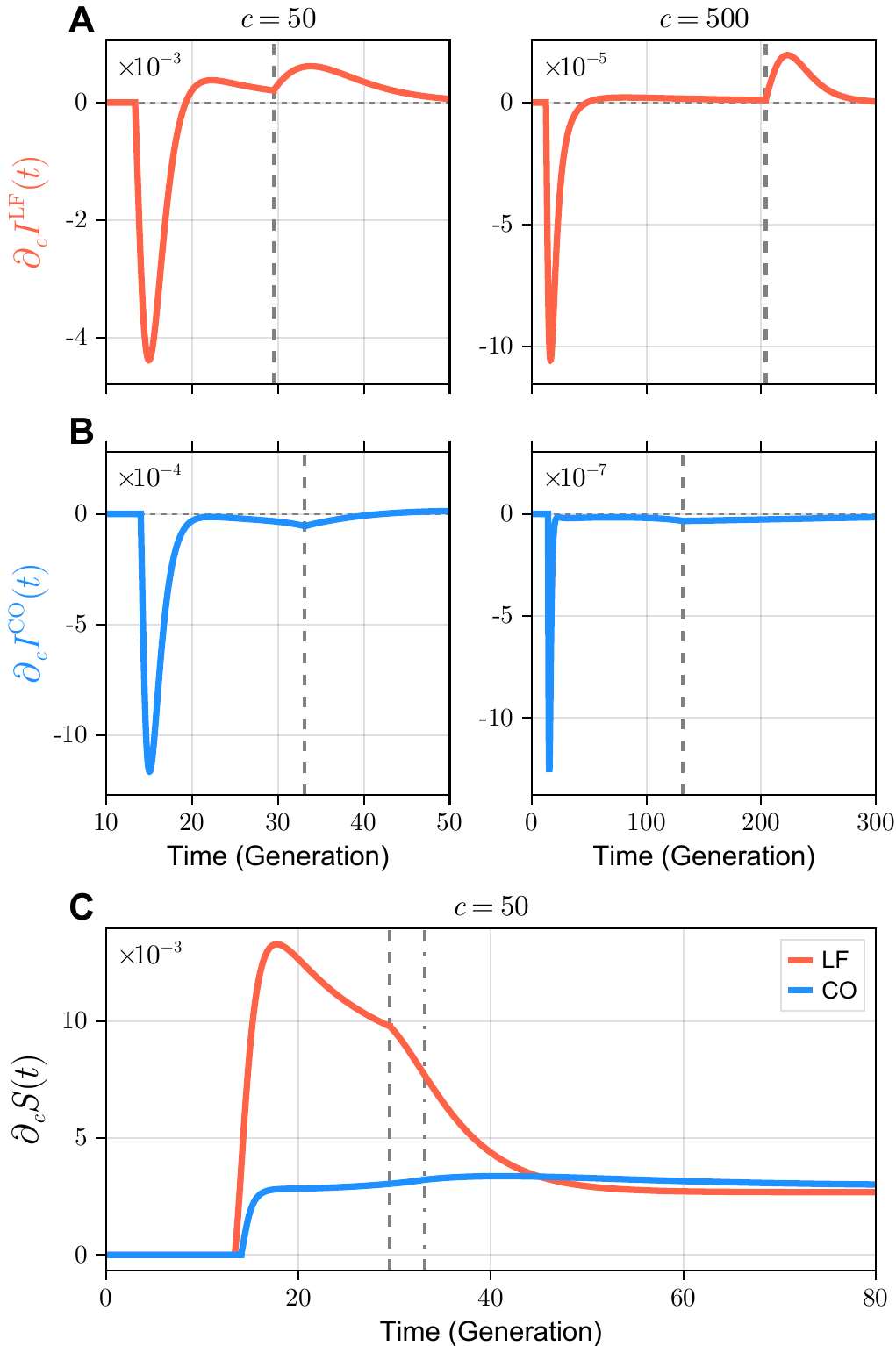}
\caption{\textbf{Temporal displacement of infection risk under LF and CO.} (\textbf{A} and \textbf{B}) Cost sensitivity $\partial_c I(t)$ under LF and CO, respectively, at $\R_0=3$, with $c=50$ (left) and $500$ (right).
Vertical dashed lines mark the termination of population distancing in each benchmark.
Under LF, the sensitivity is negative around the epidemic peak and becomes positive later, showing a temporal displacement of infections, with a pronounced positive response after distancing ends.
Under CO, it stays negative or only weakly positive, indicating weaker temporal displacement. (\textbf{C}) Cost sensitivity $\partial_c S(t)$ at $\R_0=3$ and $c=50$; dashed and dash-dot vertical gray lines mark the termination of distancing under LF and CO, respectively.
Although the asymptotic sensitivities are similar, the transient responses differ markedly: under LF, a higher infection cost initially preserves substantially more susceptibles, but much of this gain is subsequently lost as deferred infections occur; under CO, the gain is smaller and undergoes much less subsequent decline.
See Methods and Supplementary Note~\ref{SI-sec:FD-slope} for how these sensitivities are computed.
Parameter-plane comparisons of rebound size and temporal displacement are provided in Supplementary Note\,\ref{SI-sec:rebound-size-diagnostics} and figs.\,\ref{SI-fig:sfig-rebound-size}--\ref{SI-fig:sfig-rebound-size-global}.}
\label{fig:deltaI}
\end{figure}

\subsection*{Temporal displacement of infection risk}
Voluntary distancing and centralized mitigation reshape epidemic timing differently.
As infection cost $c$ rises, peak prevalence declines sharply under LF but only modestly under CO (Supplementary Fig.~\ref{SI-fig:peaksupp}).
Under LF, however, much of the infection avoided around the peak is deferred.

To track how stronger distancing redistributes infection risk over time, we examine the cost sensitivity of the infectious trajectory at fixed $\R_0$,
\[
\partial_c I(t):=\lim_{\Delta c\to 0}
\frac{I(t;c+\Delta c)-I(t;c)}{\Delta c},
\]
together with the corresponding sensitivity $\partial_c S(t)$ (Fig.~\ref{fig:deltaI}; Methods).
Under LF, the strongly negative prevalence sensitivity near the peak reflects greater investment and stronger peak suppression as infection cost rises.
The infections suppressed around the peak are displaced later in time, producing a positive prevalence response that becomes particularly pronounced after population distancing ends (panel A).
By contrast, the corresponding prevalence response under CO is only weakly positive or remains negative (panel B).
The consequence is visible in $\partial_c S(t)$: stronger distancing under LF initially preserves substantially more susceptibles, but much of this additional susceptible population is subsequently eroded as deferred infections occur (panel C).
By the end of the epidemic, only a similar marginal reduction in final epidemic size remains under LF and CO, as indicated by $\partial_c S(\infty)$.
Thus, much of the additional susceptible population preserved by LF during distancing reflects delayed rather than prevented infection.

These timing differences help explain why the deviator's response to greater population investment differs between LF and CO backgrounds (Fig.~\ref{fig:deviator}).
Greater background investment lowers infection risk around the peak, contributing to free-riding while the deviator is distancing.
In the LF examples shown, greater background investment raises infection risk after the deviator's own distancing has ended, especially after population distancing ends.
This deferred risk reinforces substitution through the futility contribution, whereas the corresponding risk reduction in the CO trajectories strengthens earlier effort and can support complementarity.
The broader parameter comparisons are consistent with this reading: the post-distancing contribution is generally negative under LF, whereas under CO it can take either sign (Supplementary Figs.~\ref{SI-fig:sfig-sensitivity-co-grid} and \ref{SI-fig:sfig-sensitivity-lf-grid}).

\begin{figure*}[t!]
\centering
\includegraphics[width=\textwidth]{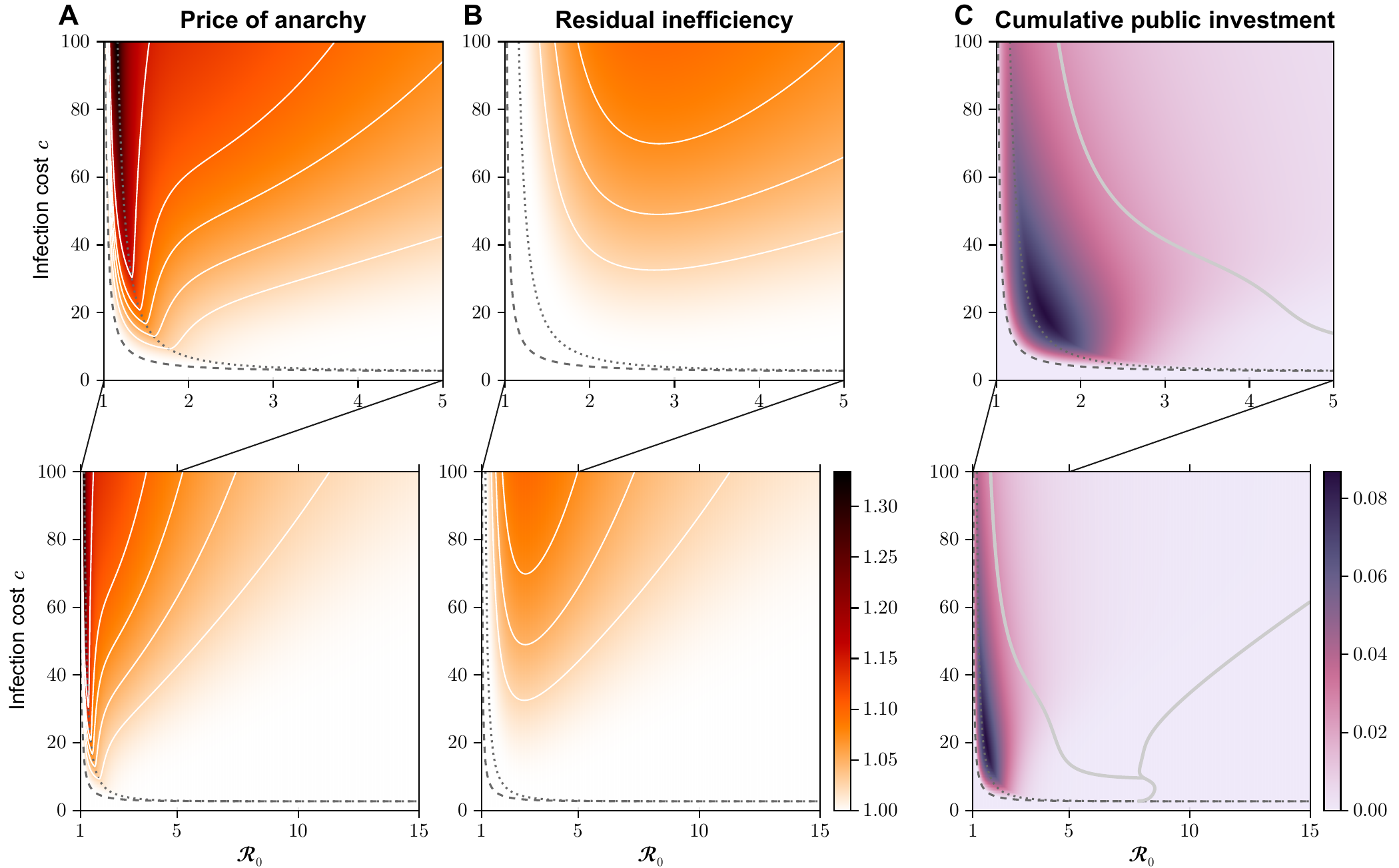}
\caption{\textbf{Welfare leverage of adaptive intervention.}  (\textbf{A}) Price of anarchy without intervention, $J_\mathrm{soc}^\mathrm{LF}/J_\mathrm{soc}^\mathrm{CO}$. (\textbf{B}) Residual inefficiency under adaptive intervention, $J_\mathrm{soc}^\mathrm{AO}/J_\mathrm{soc}^\mathrm{CO}$. (\textbf{C}) Optimal cumulative public investment normalized by the infection cost, $c^{-1}\int_0^\infty p(t)S(t)\,\mathrm{d}t$.
In each column, the upper plot enlarges the $\R_0\le5$ region of the lower plot.
A shared color scale in (A) and (B) enables direct comparison of inefficiency before and after intervention.
Consistent with the regime classification in Fig.\,\ref{fig:delV-delA}B, high price of anarchy in Zone 1 is largely eliminated by adaptive control, coinciding with the largest public investment.
Zone 2 retains non-negligible residual inefficiency despite limited public spending.
Heatmaps follow the plotting conventions of Fig.\,\ref{fig:delV-delA}.}
\label{fig:phasediagram}
\end{figure*}

\subsection*{Regime-dependent policy objectives, leverage, and timing}
AO's predominantly private pre-peak mitigation is consistent with the stronger peak suppression observed under LF than CO in the preceding comparison (Supplementary Fig.~\ref{SI-fig:peaksupp}).
Such private distancing can suppress the peak while deferring infections to later times, leaving unresolved risk that, from the authority's perspective, represents an \textit{infection debt} (Fig.~\ref{fig:deltaI}).
Reducing this burden gives the authority a reason to extend mitigation beyond private effort, offering a reading of AO's late concentration of public provision (Fig.~\ref{fig:temporal}).
Anticipated protection against this later risk can in turn strengthen earlier private effort through futility relief (Fig.~\ref{fig:deviator}D), providing an interpretation of AO's crowding-in (Fig.~\ref{fig:delV-delA}A).

The scope for welfare improvement and private burden relief differs across the three policy zones introduced above.
Figure~\ref{fig:phasediagram} compares the price of anarchy, $J_\mathrm{soc}^{\mathrm{LF}}/J_\mathrm{soc}^{\mathrm{CO}}$, with residual inefficiency under AO, $J_\mathrm{soc}^{\mathrm{AO}}/J_\mathrm{soc}^{\mathrm{CO}}$, and the optimal public investment.
Unity denotes CO-level efficiency for both ratios.

In Zone~1, the largest price of anarchy accompanies an investment shortfall relative to CO, suggesting substantial scope for corrective public provision (Fig.~\ref{fig:phasediagram}A).
Cumulative public investment is correspondingly largest here (panel C, normalized by $c$), and intervention recovers much of the welfare loss, bringing residual inefficiency close to unity across much of the zone (panel B).
The cumulative shortfall does not, however, imply a shortfall at every stage: pre-peak mitigation remains predominantly private wherever it occurs, while public effort is concentrated after private distancing ends (Fig.~\ref{fig:temporal}A and \ref{fig:temporal}B).
Substantial welfare correction thus coexists with predominantly private peak mitigation.

In Zone~2, LF investment already exceeds the CO benchmark, suggesting limited scope for welfare improvement through simply adding mitigation.
Public provision could nevertheless replace private effort and transfer part of the distancing burden to the authority.
Yet AO can increase that burden through crowding-in (Fig.~\ref{fig:delV-delA}A), even though we select the largest cumulative public investment among policies whose societal costs fall within a prescribed tolerance (Methods).
The preceding interpretation suggests a tension: public provision can address the infection debt, but anticipated protection can induce still more private effort where investment is already excessive.
This tension offers a reading of the small total public investment (Fig.~\ref{fig:phasediagram}C), much of which is supplied after even the private incentive to distance has vanished at high $c$ (Supplementary Fig.~\ref{SI-fig:sfig-late-phase-mm}).
The substantial inefficiency remaining under AO is consistent with this limited scope for correction (Fig.~\ref{fig:phasediagram}B).

In Zone~3, intervention yields no resolvable welfare improvement.
LF and CO are nearly aligned, with even CO achieving little cost reduction relative to no distancing baseline (Supplementary Fig.~\ref{SI-fig:sfig-co-vs-no-distancing}).
Rapid transmission can interrupt planned distancing while realized effort may mainly delay infection, limiting its benefit.
These comparisons suggest that the small investment gap and price of anarchy near unity reflect limited benefit from distancing itself, rather than a large mitigation benefit already secured by voluntary action.
Even under the same selection rule, cumulative public investment remains negligible (Methods).
Representative outcomes are summarized in Supplementary Table~\ref{SI-tab:c-policy-summary}.

Both the public-goods benefit of prevention and the perfect instantaneous substitutability of public and private investment make crowding-out a natural expectation.
Yet welfare gains from optimal public provision can come with a greater private distancing burden.

\section*{Discussion}
This study characterizes welfare-optimal public mitigation when rational private response is part of the optimization problem.
The adaptive optimum combines predominantly private pre-peak mitigation with late public provision, yet public support can increase cumulative private investment.
These features coexist across broad regions of the explored parameter plane, while welfare gains and public spending vary across regimes.
Welfare improvement under optimal intervention need not be accompanied by relief from private distancing burdens.
In the under-investment regime, substantial welfare correction still leaves individuals supplying most pre-peak mitigation; in the over-investment regime, intervention can increase private investment further.

The individual-level analysis helps interpret this structure by separating contemporaneous free-riding from the effects of infection risk at other times.
Mitigation by others can preserve the opportunity to carry out planned distancing and reduce the chance that earlier effort merely delays infection.
Both contributions can support complementarity in cumulative investment.
In particular, anticipated protection after private distancing can strengthen earlier effort, offering an interpretation of why late public provision and crowding-in occur together.
The deviation analysis establishes these responses against prescribed trajectories; their application to AO remains a mechanistic interpretation of the equilibrium results.

Previous epidemic-distancing studies have shown that decentralized investment can exceed the social optimum through intertemporal incentives~\cite{garibaldi2024,rachel2026}, that individual decisions can be strategic complements under particular contact technologies~\cite{chen2012,bosco2026}, and that public action can crowd in private prevention under other epidemic formulations~\cite{li2017,adriani2021}.
These findings motivate policy analysis that accounts for private responses, as in hierarchical models where authorities anticipate rational private behavior~\cite{schnyder2023,aurell2022}.
Within this policy framework, we examine direct public provision of the same mitigation input that individuals supply voluntarily.
This allows us to ask whether welfare-optimal provision replaces or increases cumulative private investment when the two inputs are perfect substitutes at each instant, and to interpret that response through the timing of infection risk.
The free-riding incentive remains present, but it alone does not determine the response once actions at different times are coupled through the anticipated epidemic trajectory.

The results concern homogeneous, fully informed individuals facing symmetric costs and the same public and private mitigation technology.
The temporal mechanisms also depend on how future costs and infection states enter decisions.
With no discounting and costs evaluated over the whole epidemic, merely delaying infection does not reduce its expected cost.
Discounting or excluding costs beyond an evaluation horizon would give delay a value of its own and could reduce the dependence of earlier effort on later infection avoidance.
Individuals also recognize infection immediately and cease private distancing; delayed recognition would separate infection from the cessation of expenditure, potentially changing the temporal structure of the investment response.
At the policy level, the authority can commit to its announced schedule, so the credibility of later protection is relevant to its anticipated effect on earlier effort.
These results address aggregate efficiency and private burden under direct public provision; investment above the centralized benchmark does not rule out other grounds for intervention.

For costly actions whose benefits depend on an evolving future state, anticipated public protection can change the value of effort undertaken earlier.
Policy design must therefore consider how its timing reshapes private incentives as well as infection risk.
In the present model, welfare-optimal public provision can increase cumulative private investment even though the public-goods benefit of prevention and instantaneous substitutability suggest crowding-out.

\matmethods{
\small
Throughout the Methods, admissible investment strategies are nonnegative, piecewise continuous, and have finite cumulative level over the relevant time interval; we denote this class by $\mathscr{A}$.
All optimization problems below are posed on an infinite horizon to avoid an externally imposed terminal time influencing the optimal strategy.
Finite-horizon transversality conditions do not automatically extend to this setting~\cite{halkin1974,shell1969,aseev2004}.
Finite termination of optimal investment permits equivalent formulations with a free terminal time and a terminal cost accounting for all subsequent infection costs.
We use these formulations to derive the asymptotic boundary conditions for the infinite-horizon problems (Supplementary Notes~\ref{SI-sec:CO}--\ref{SI-sec:Finite-Termination}).
The boundary value problems use $S(0)=1-\varepsilon$ and $I(0)=\varepsilon$, with $\varepsilon=10^{-13}$.

\subsection*{Control-only optimum}
The public authority chooses an admissible public investment $p\in\mathscr{A}$ to minimize the cumulative social cost
\begin{subequations}
\be
J_\mathrm{soc}[p]=\int_{0}^{\infty}\![p(t)S(t)+c\,I(t)]\,\mathrm{d}t
\label{eq:CO}
\ee
subject to
\be\begin{cases}
~\dot{S} = -\R_{t}SI \\
~\dot{I} = +\R_{t}SI -I
\end{cases}
\ee
\end{subequations}
with $\R_t=\R_0/(1+p(t))$.
Applying Pontryagin's maximum principle (PMP), we introduce costates $\lambda_S$ and $\lambda_I$ and write $\Phi=(\lambda_I-\lambda_S)I$.
The optimal policy is therefore
\be
p = \begin{cases}
~\alpha(\Phi) &\text{if }\Phi > 1/\R_{0} \\
~0 &\text{otherwise}
\end{cases}
\ee
where $\alpha(\Phi):=(\R')^{-1}(-1/\Phi)$, with prime denoting the derivative with respect to $p$.

The optimal trajectory therefore satisfies
\begin{subequations}
\label{CO-BVP}
\be
\begin{cases}
~\dot{S}=-\R_{t}SI \\
~\dot{I}=+\R_{t}SI -I \\
~\dot{\Phi}=\big(\R_{t}S+\R_{t}I-1\big)\Phi +p\,(S+I)
\end{cases}
\ee
with boundary conditions
\be
S(0)=1-\varepsilon,\quad I(0)=\varepsilon,\quad \lim_{t\to\infty}\frac{\Phi}{I}=\frac{c}{1-\mathcal{R}_{0}S(\infty)}.
\ee
\end{subequations}
The derivation is given in Supplementary Note\,\ref{SI-sec:CO}.

For given parameter values, we denote the optimal public investment profile by $p=\mathrm{CO}[\R_0,c]$.
The public investment activation boundary is given in Supplementary Note~\ref{SI-sec:ActBdry}.

\subsection*{Rational population response under public investment}
Let $\mathrm{Br}[p,\bar v]$ denote the best response of a representative individual when the population follows the average strategy $\bar v(t)$ under a prescribed public investment profile $p(t)$.
Given $(\R_0, c)$ and admissible profiles $p,\bar{v}\in\mathscr{A}$, the representative agent chooses an admissible control $v\in\mathscr{A}$ to minimize
\begin{subequations}
\be
J_\mathrm{rep}[v; p, \bar{v}] := \int_0^\infty\big(vP_S+cP_I\big)\,\d t
\ee
subject to
\be
\label{BR-OCP}
\begin{cases}
~\dot{\bar{S}} = -\bar{\R}_{t}\bar{S}\bar{I} \\
~\dot{\bar{I}} = +\bar{\R}_{t}\bar{S}\bar{I} -\bar{I}
\end{cases}~\text{and}\quad
\begin{cases}
~\dot{P_{S}}=-\R_{t}P_{S}\bar{I} \\
~\dot{P_{I}}=+\R_{t}P_{S}\bar{I} -P_{I}
\end{cases},
\ee
\end{subequations}
where $\bar{\R}_t=\R_0/(1+\bar{a}(t))$ and $\R_t=\R_0/(1+a(t))$.
The population's joint investment $\bar{a}(t)=p(t)+\bar{v}(t)$ drives the aggregate dynamics $\big(\bar{S}(t),\bar{I}(t)\big)$, whereas the representative individual's joint investment $a(t)=p(t)+v(t)$ drives the individual-level state probabilities $\big(P_{S}(t),P_{I}(t)\big)$.
Writing $q=q_I-q_S$, where $q_X$ is the costate associated with $P_X$, gives $q_I\equiv c$ and $\varphi=q\bar I$.
A Nash equilibrium under public investment is reached when the representative best response coincides with the population strategy: given $p(t)$, we seek $v(t)$ by satisfying
\be
v=\bar{v}=\mathrm{Br}[p,\bar{v}]
\ee
subject to \eqref{BR-OCP}.
At equilibrium the representative individual and the population follow the same strategy, so $a\equiv\bar{a}$, $S:=\bar{S}=P_{S}$, and $I:=\bar{I}=P_{I}$.
The equilibrium conditions then reduce to the boundary value problem
\begin{subequations}
\label{Nash-BVP}
\be
\begin{aligned}
\dot{S} &= -\R_{t}SI \\
\dot{I} &= +\R_{t}SI -I \\
\dot{\varphi} &= (\R_{t}S+\R_{t}I-1)\varphi +vI \\
v &= \begin{cases}
~\alpha(\varphi)-p  &\text{if }\varphi>-1/\R'(p) \\
~0 &\text{otherwise}
\end{cases}
\end{aligned}\ee
with boundary conditions
\be
S(0)=1-\varepsilon,\quad I(0)=\varepsilon,\quad \lim_{t\to\infty}\frac{\varphi}{I}=c.
\ee
\end{subequations}
The derivation is given in Supplementary Note\,\ref{SI-sec:Follower}.

In the special case of $p\equiv0$, the model recovers the voluntary-distancing setting of Reluga~\cite{reluga2010}, giving the LF equilibrium.
We denote the corresponding equilibrium strategy by $v=\mathrm{LF}[\R_0,c]$.
Its activation boundary is given in Supplementary Note~\ref{SI-sec:ActBdry}.

\subsection*{Unilateral-deviation analysis}
For a prescribed population trajectory, the deviator solves the representative-individual best-response problem with $p\equiv0$, without imposing the equilibrium condition.
In Fig.\,\ref{fig:deviator}, the background follows either $\mathrm{LF}[\R_0,\bar c]$ or $\mathrm{CO}[\R_0,\bar c]$; varying $\bar c$ changes its cumulative investment.
We use $\bar c=0,1,\dots,1000$ for panels A and B and $0,1,\dots,700$ for the insets, since the deviator's optimal investment is already zero beyond the latter range.

\subsection*{Adaptive optimum}
We now determine the optimal public investment policy while internalizing the follower-side equilibrium response characterized by \eqref{Nash-BVP}.
The public authority chooses $p(t)$ while accounting for the endogenous voluntary response $v(t)$ generated by the population.
Formally, the \emph{adaptive optimum (AO) problem} seeks an admissible control $p\in\mathscr{A}$ that minimizes
$\int_0^\infty[(p+v)S+cI]\,\mathrm{d}t$ subject to the equilibrium dynamics \eqref{Nash-BVP}.
For AO, Seierstad and Syds{\ae}ter~\cite{seierstad2009} justify the vanishing Hamiltonian.
Using $\Phi=(\lambda_I-\lambda_S)I$, $k=\lambda_q/S$, and $F=\Phi+k\varphi$, where $\lambda_q$ is the costate associated with $q$, the optimal public investment rule uses the threshold
\be
F_{\mathrm{thr}}(\varphi,k):=\begin{cases}
~\varphi\left(1+\sqrt{k\left(\dfrac{1}{\sqrt{\R_{0}\varphi}}-1\right)}\right)^2 &\substack{\text{if }k<0\\\text{and }\varphi>1/\R_{0},}\\
~\max\{\varphi,1/\R_{0}\} &\text{otherwise}.
\end{cases}
\ee
The adaptive optimum is characterized by the asymptotic boundary value problem
\begin{subequations}
\label{eq:bvp}
\be\left\{\begin{aligned}
\dot{S} &= -\R_{t}SI, \\
\dot{I} &= +\R_{t}SI -I, \\
\dot{\varphi} &= \big(\R_{t}S+\R_{t}I-1\big)\varphi +vI, \\
\dot{F} &= (\R_{t}S+\R_{t}I-1)F +(a+kv)(S+I)+\dot{k}\varphi(S+I)/I, \\
\dot{k} &= -\mathbb{1}_{v>0}I\alpha'(\varphi)(1+k-F/\varphi),
\end{aligned}\right.\ee
with
\be
\begin{aligned}
p &= \begin{cases}
~\alpha(F)\quad\;\  &\text{if }F>F_{\mathrm{thr}},\\
~\alpha(\varphi) &\text{if }F\le F_{\mathrm{thr}},\ k\ge0,\ \max\{F,\varphi\}>1/\R_{0},\\
~0 &\text{otherwise},
\end{cases}\\
v &= \begin{cases}
~\alpha(\varphi)-p &\text{if }\varphi>-1/\mathcal{R}'(p),\\
~0 &\text{otherwise},
\end{cases}
\end{aligned}
\ee
and boundary conditions
\be
S(0)=1-\varepsilon,\quad I(0)=\varepsilon,\quad \lim_{t\to\infty}\frac{\varphi}{I}=c,\quad \lim_{t\to\infty}\frac{F}{I}=c\,\frac{1+k(\infty)}{1-\R_{0}S(\infty)}.
\ee
\end{subequations}
The terminal value $k(\infty)$ is not prescribed by \eqref{eq:bvp}, so the BVP can yield a family of candidate trajectories indexed by this remaining degree of freedom.
We therefore optimize the computed objective over $k(\infty)$ and select the minimizing candidate.
We treat differences in the normalized objective $J/c$ within $2\times10^{-10}$ as ties.
Within this tie band, we report the candidate with the largest cumulative public investment.
Numerical ODE integration is restricted to the active-distancing interval, while the preceding and subsequent zero-distancing segments are propagated analytically using the SIR invariant.
The numerical shooting procedure and tie-banded selection rule are described in Supplementary Notes~\ref{SI-sec:sufficiency} and~\ref{SI-sec:tie-banded-selection}; derivations and structural properties of the control rule are given in Supplementary Notes~\ref{SI-sec:AO}--\ref{SI-sec:Dynamic-properties}.
Interpretations of the reduced variables and the infection-cost parameter are provided in Supplementary Note~\ref{SI-sec:MeaningPhi}.

\subsection*{Pre-peak private share and late-phase concentration}
The \emph{pre-peak private share} is the fraction of cumulative distancing before peak prevalence, $t_p:=\arg\max_t I(t)$, supplied by private effort:
\begin{equation}
\text{Pre-peak private share}~=
\int_0^{t_p}v(t)S(t)\,\d t\Bigg/
\int_0^{t_p}a(t)S(t)\,\d t\,.
\end{equation}

The \emph{late-phase concentration} is the fraction of cumulative public investment deployed after private distancing ends:
\begin{equation}
L=\frac{\int_{\tau'_f}^{\infty}p(t)S(t)\,\d t}{\int_0^{\infty}p(t)S(t)\,\d t},\qquad
\tau'_f=\sup\bigl(\{0\}\cup\{t:v(t)>0\}\bigr).
\end{equation}
A conservative cutoff instead uses $\tau_f:=\min_{\tau}\{\tau:\varphi(t)\le1/\R_0\ \text{for all }t\ge\tau\}$, excluding periods when private incentives persist but public provision fully substitutes for private effort (Supplementary Fig.~\ref{SI-fig:sfig-late-phase-mm}).
For both diagnostics, ratios with zero denominators are undefined and displayed as $0$ in Fig.~\ref{fig:temporal}.

\subsection*{Construction of zone boundaries}
The zone boundaries in Figs.\,\ref{fig:delV-delA}B and \ref{fig:phasediagram}C were constructed as a partition of the computed $(\R_{0},c)$ grid.
At each grid point, we first compare solutions of the AO boundary value problem \eqref{eq:bvp} with positive cumulative public investment, $P>0$, against the $P=0$ solution, which coincides with the LF outcome.
If no $P>0$ solution improves the normalized objective by more than the tie band of the AO selection rule, the point is assigned to Zone~3, where active intervention has no resolvable welfare advantage over LF.

All remaining grid points are split by the sign of $\Delta A=A^{\mathrm{LF}}-A^{\mathrm{CO}}$: $\Delta A<0$ defines Zone~1 and $\Delta A>0$ defines Zone~2.

\subsection*{Functional derivative decomposition of deviator investment}
To quantify how the background population's distancing reshapes the deviator's cumulative investment, we use the functional derivative with respect to the background infectious fraction $\bar I$, characterized by
\be
\delta A_\mathrm{dev}=\int_0^\infty\frac{\delta A_\mathrm{dev}}{\delta\bar I(t)}\,\delta\bar I(t)\,\d t,
\ee
where $\delta(\cdot)$ denotes the first-order change induced by an admissible perturbation of the population strategy, with $\R_0$, $c$, and the initial conditions held fixed.

Let $[t_g,t_f]$ denote the deviator's active interval, and write $q=q_I-q_S$.
On the active interval, the optimal response $v=\alpha(q\bar I)$ satisfies
\be
\delta v=\frac{\R_t}{2}\big(q\,\delta\bar I+\bar I\,\delta q\big)
\ee
for the hyperbolic transmission function.
Differentiating $A_\mathrm{dev}=\int_0^\infty vP_S\,\d t$ and eliminating $\delta P_S$ and $\delta q$ using the state and adjoint equations gives the following three-term decomposition (Supplementary Note~\ref{SI-sec:FD}), with each term interpreted below:
\be
\label{isensitivity}
\begin{aligned}
\frac{\delta A_\mathrm{dev}}{\delta\bar I(t)}
&=-\R_t\int_t^\infty vP_S\,\d\tau
+\frac12 cP_S(\infty)\R_t\mathbb{1}_{[t_g,t_f]}(t)\\
&\quad-\frac12 cP_S(\infty)q(t)P_S(t)\R_t\mathbb{1}_{[t_g,\infty)}(t)\\
&\qquad\times\int_{t_g}^{\min(t_f,t)}\frac{\R_s\bar I(s)}{q(s)P_S(s)}\,\d s,
\end{aligned}
\ee
where $\mathbb{1}_{[a,b]}$ denotes the indicator function.

\textit{Interruption relief.} The first term captures how prevalence changes cumulative investment through $P_S$, with $v$ held fixed.
Lower background prevalence allows the deviator to remain susceptible for longer and carry out more of the same plan.
The term is nonpositive and vanishes for $t\ge t_f$.

\textit{Free-riding.} The second term comes from the $q\,\delta\bar I$ part of $\delta v$: lower prevalence reduces the need for distancing with the valuation $q$ held fixed.
This adjustment acts only on $[t_g,t_f]$ and is the only nonnegative term, hence the only contribution through which lower prevalence reduces cumulative investment.

\textit{Futility relief.} The third term comes from the $\bar I\,\delta q$ part of $\delta v$, through which later infection risk changes earlier investment by changing its valuation.
Lower subsequent prevalence reduces the probability that earlier effort merely postpones infection, but the resulting increase in planned investment also raises expected expenditure.
The additional expenditure does not reverse the sign of the avoided infection cost, which motivates calling the full contribution \textit{futility relief} (Supplementary Note~\ref{SI-sec:FD}).
The term is nonpositive and acts for $t>t_g$, including risk changes after investment ends at $t_f$.

Before the active interval, only interruption relief operates; afterward, only futility relief operates.
In each outer window, the functional derivative is a nonpositive constant, so the first-order response depends only on the time-integrated prevalence reduction.

\subsection*{Response slope and cost sensitivities}
We next convert the time-resolved derivative into the scalar response slope used to diagnose complementarity in cumulative investment.
For either an LF-type or CO-type background population, the population investment is adjusted by varying $\bar{c}$, and we refer to $\partial A_\mathrm{dev}/\partial A_\mathrm{pop}$ as the deviator response slope:
\be
\frac{\partial A_\mathrm{dev}}{\partial A_\mathrm{pop}}=\frac{\partial A_\mathrm{dev}/\partial\bar{c}}{\partial A_\mathrm{pop}/\partial\bar{c}}=\left( \frac{\partial A_\mathrm{pop}}{\partial \bar{c}} \right)^{-1}\int_0^\infty\frac{\delta A_\mathrm{dev}}{\delta \bar{I}(t)}\frac{\partial \bar{I}(t; \bar{c})}{\partial \bar{c}}\,\d t\,,
\label{dAdA}
\ee
where $\partial\bar{I}(t; \bar{c})/\partial \bar{c}$ is the derivative of the background infectious trajectory with respect to the background infection cost parameter $\bar{c}$ for fixed $\mathcal{R}_{0}$.
Substituting the three terms of \eqref{isensitivity} into this integral gives the decomposition of the response slope in Fig.\,\ref{fig:deviator}C and \ref{fig:deviator}D.
Restricting the integral in \eqref{dAdA} to $t>t_f$ gives the post-distancing component of futility relief in Fig.\,\ref{fig:deviator}D, since only the third term of \eqref{isensitivity} survives in this window.

Both $\partial\bar{I}(t; \bar{c})/\partial\bar{c}$ and $\partial A_\mathrm{pop}/\partial\bar{c}$ were evaluated numerically.
The finite-difference step $\Delta\bar{c}>0$ was chosen by requiring the second-order remainder in the perturbed terminal condition for the corresponding background to remain below $10^{-10}$.
Figures~\ref{SI-fig:sfig-gateaux-validation-lf} and~\ref{SI-fig:sfig-gateaux-validation-co} compare the functional-derivative estimate of $\partial A_{\mathrm{dev}}/\partial \bar{c}$ with direct finite-difference recomputation at $\bar{c}+\Delta\bar{c}$, showing close agreement.
The cost sensitivities $\partial_cI(t)$ and $\partial_cS(t)$ in Fig.\,\ref{fig:deltaI} are the same finite-difference derivatives, evaluated along LF and CO trajectories.

\subsection*{Use of Generative AI}
The authors used generative AI tools from OpenAI (GPT-5.5 and GPT-6 Astra) and Anthropic (Claude Opus 4.6, 4.8 and 5.5) to assist with writing and editing the manuscript and supporting information.
The tools also assisted with a second review of the proofs in the supporting information, examination of the numerical implications of the tie-breaking rule, development of test code in preparation for public release, and LaTeX formatting.
The authors take responsibility for the AI-assisted work and the final content of the manuscript and supporting information.

\subsection*{Preprint and supporting information}
This manuscript is an arXiv preprint.
The supporting information is available upon request by emailing \href{mailto:henrikwjkim@gmail.com}{henrikwjkim@gmail.com}.
}
\showmatmethods

\acknow{We gratefully acknowledge the UNIST Supercomputing Center for the support of computing resources. This work was supported by the National Research Foundation of Korea Grants RS-2023-00263411 and RS-2024-00353098 funded by the Ministry of Science and ICT.}
{\showacknow}

{\dataavail{The code used to generate, process, and analyze the data is publicly available on GitHub (\url{https://github.com/WooJoongKim0107/EpiDist\_public.jl}).}}

\bibliography{sdgame}
\end{document}